\documentclass[aps,prl,twocolumn,twoside,superscriptaddress,nofootinbib,preprintnumbers,floatfix,longbibliography]{revtex4-2}

\makeatletter
\renewcommand\onecolumngrid{%
  \do@columngrid{one}{\@ne}%
  \def\set@footnotewidth{\onecolumngrid}%
}
\makeatother

\usepackage{hyperref}
\usepackage{graphicx}
\usepackage{amsmath,amssymb,mathtools}
\usepackage{mathrsfs}
\usepackage{xspace}
\usepackage{amsfonts}
\usepackage{color}
\usepackage{xcolor}
\usepackage{booktabs,siunitx}
\usepackage[normalem]{ulem}

\newcommand{\nn}{\nonumber}
\allowdisplaybreaks[4]

\newcommand{\eps}{\epsilon}
\newcommand{\zb}{\bar z}
\newcommand{\dd}{\mathrm{d}}
\newcommand{\dbar}{\mathord{\mathrlap{\mkern3mu\boldsymbol{\mathchar'26}}\dd}}

\newcommand{\Li}{\mathrm{Li}}
\newcommand{\J}{\mathcal J}
\newcommand{\cE}{\mathcal E}
\newcommand{\GLO}{G^{\rm LO}}
\newcommand{\GNLO}{G^{\rm NLO}}
\newcommand{\MSbar}{\overline{\rm MS}}

\usepackage{tikz}
\usetikzlibrary{calc,arrows.meta,decorations.pathreplacing}
\definecolor{illuInk}{HTML}{0B0B0B}     
\definecolor{illuInkB}{HTML}{52514E}    
\definecolor{illuMuted}{HTML}{898781}   
\definecolor{illuHair}{HTML}{C3C2B7}    
\definecolor{illuGrid}{HTML}{D9DFE7}    
\definecolor{illuJet}{HTML}{2A78D6}     
\definecolor{illuJetM}{HTML}{86B6EF}    
\definecolor{illuJetL}{HTML}{DCEAFB}    
\definecolor{illuOther}{HTML}{ABA9A1}   
\definecolor{illuOtherL}{HTML}{ECEBE7}  
\definecolor{illuDet}{HTML}{EB6834}     
\definecolor{illuSkyEdge}{HTML}{D9E1EB} 
\definecolor{illuSkyPatch}{HTML}{F3F6FA}
\DeclareUrlCommand\file{\urlstyle{tt}}
\begin{document}
\title{Three-point energy correlator at next-to-leading order in the collinear limit of $\mathcal N=4$ super Yang-Mills theory}

\author{Kai Yan}
\email{yan.kai@sjtu.edu.cn}
\affiliation{School of Physics and Astronomy, Shanghai Jiao Tong University, Shanghai 200240, China}
\affiliation{Key Laboratory for Particle Astrophysics and Cosmology (MOE), Shanghai 200240, China}

\author{Xiaoyuan Zhang}
\email{xyz2@mit.edu}
\affiliation{Center for Theoretical Physics -- a Leinweber Institute, Massachusetts Institute of Technology, Cambridge, MA 02139, USA}
\affiliation{The NSF AI Institute for Artificial Intelligence and Fundamental Interactions}

\begin{abstract}
We present the first analytic result for the full shape dependence of the three-point energy correlator at next-to-leading order in the collinear limit of $\mathcal{N}=4$ super Yang-Mills theory. The real and virtual contributions are constructed from different lightlike limits of a common correlation-function integrand. The analytic result is expressed in terms of single-valued polylogarithms of up to weight four, characterized by an eight-letter symbol alphabet, and elliptic multiple polylogarithms. The underlying elliptic geometry emerges from the integration over real radiation in overlapping splitting channels and is associated with a $\Gamma_0(4)$ family of elliptic curves. In the squeezed limit, our results reproduce spin-three light-ray exchange and provide new data for the light-ray operator product expansion.
\end{abstract}

\preprint{MIT-CTP 6181}

\maketitle

\section{Introduction}

Energy Correlators (EC) possess a unique status in quantum field theory, both as infrared-safe collider observables~\cite{Basham:1978bw,Basham:1978zq,Kinoshita:1962ur,Lee:1964is} and
as correlation functions of light-ray operators at null
infinity~\cite{Sveshnikov:1995vi,Tkachov:1995kk,Korchemsky:1997sy,Korchemsky:1999kt,Belitsky:2001ij,Hofman:2008ar}.
See Ref.~\cite{Moult:2025nhu} for a recent review. Inspired by the success of the scattering amplitudes program, recent studies have uncovered mathematical structures intrinsic to EC. These findings deepen our understanding of quantum field theory and open new avenues for precision calculations relevant to collider measurements~\cite {Chen:2020vvp,Komiske:2022enw,CMS:2024mlf,Lee:2022uwt,Chen:2023zlx,ALICE:2024dfl,STAR:2025jut,Electron-PositronAlliance:2025fhk,Jaarsma:2025tck,Gao:2026xuq,Holguin:2026vld,Gao:2026hoj}.

Significant progress has recently been made in the analytic understanding 
of energy correlators. The two-point energy correlator (EEC) is known analytically
through next-to-next-to-leading order (NNLO)~\cite{Belitsky:2013ofa,Henn:2019gkr,Schwartz:2026kmx} in $\mathcal{N}=4$ super Yang-Mills theory (SYM), along with non-perturbative constraints at finite coupling~\cite{Dempsey:2025yiv}.
In QCD,
it is available analytically through next-to-leading order (NLO)~\cite{Dixon:2018qgp,Luo:2019nig,Gao:2020vyx}. 
Generalizing the EEC to multiple detectors opens up a much richer kinematic space. The
three-point energy correlator (E3C) is known analytically at leading order
(LO)~\cite{Chen:2019bpb,Yan:2022cye,Yang:2022tgm,Yang:2024gcn}, as is the four-point
correlator (E4C) in the collinear limit of $\mathcal{N}=4$
SYM~\cite{Chicherin:2024ifn}, for which differential equations at generic angles have been studied~\cite{Ma:2025qtx}.

The multi-point ECs arise as natural building blocks for detector observables, making their
underlying mathematical structures already visible at LO.
In $\mathcal{N}=4$ SYM, studies of the E3C and E4C
uncovered cluster-algebraic structures in their symbol
alphabets~\cite{Kaufman:2026zrn}
and established their connections 
with star integrals via Mellin space~\cite{Volovich:2026pup}. These developments suggest that detector observables exhibit
organizing principles of their own, complementing recent advances
in the geometric and analytic understanding of perturbative
QFT~\cite{He:2024hbb,Correia:2025wtb,Giroux:2026tgd}.
The calculational power of identifying such structures has
been demonstrated by the analytic bootstrap 
of E3C in QCD~\cite{Gong:2025jqi}.

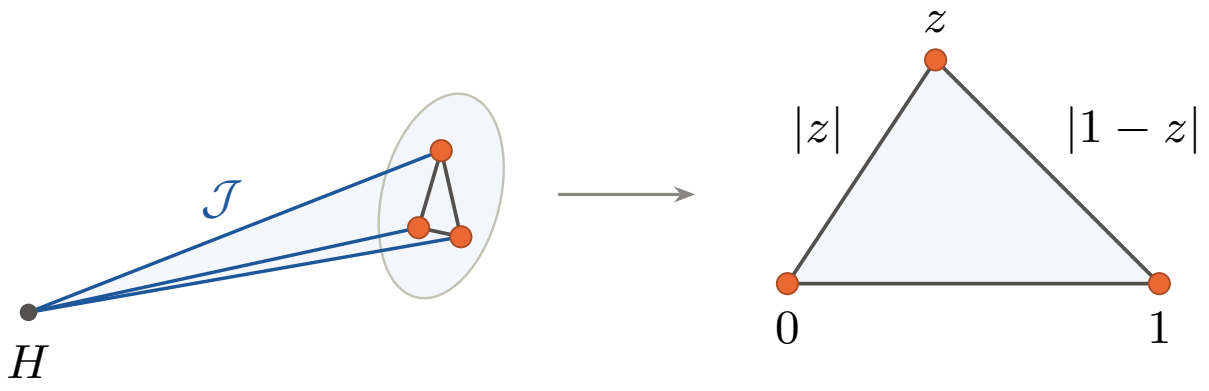
\begin{figure}[!t]
\centering
\begin{tikzpicture}[x=1cm,y=1cm,line cap=round,line join=round,font=\small,
  ray/.style={draw=illuJet!72!black,line width=.65pt},
  side/.style={draw=illuInkB,line width=.7pt},
  detector/.style={circle,fill=illuDet,draw=illuDet!72!black,line width=.35pt,
                   inner sep=0pt,minimum size=4pt}]
  \coordinate (hard) at (0,.05);
  \coordinate (left) at (2.58,.61);
  \coordinate (right) at (2.86,.55);
  \coordinate (top) at (2.73,1.12);
  \fill[illuJet!5] (hard)--(right)--(top)--cycle;
  \draw[draw=illuHair,line width=.45pt,fill=illuSkyPatch,rotate around={-14:(2.73,.82)}]
      (2.73,.82) ellipse[x radius=.39cm,y radius=.69cm];
  \foreach \pt in {left,right,top} \draw[ray] (hard)--(\pt);
  \draw[side] (left)--(right)--(top)--cycle;
  \foreach \pt in {left,right,top} \node[detector] at (\pt) {};
  \fill[illuInkB] (hard) circle[radius=1.65pt];
  \node[below=3pt] at (hard) {$H$};
  \node[text=illuJet!72!black] at (1.28,.80) {$\mathcal J$};

  \draw[illuMuted,-{Stealth[length=4pt]},line width=.6pt] (3.51,.83)--(4.41,.83);

  \coordinate (zero) at (5.02,.24);
  \coordinate (one) at (7.48,.24);
  \coordinate (shape) at (6.00,1.72);
  \fill[illuJet!5] (zero)--(one)--(shape)--cycle;
  \draw[side] (zero)--(one)--(shape)--cycle;
  \foreach \pt in {zero,one,shape} \node[detector] at (\pt) {};
  \node[below=2pt] at (zero) {$0$};
  \node[below=2pt] at (one) {$1$};
  \node[above=2pt] at (shape) {$z$};
  \path (zero)--(shape) node[midway,above left=0pt] {$|z|$};
  \path (shape)--(one) node[midway,above right=0pt] {$|1-z|$};
\end{tikzpicture}
\caption{Three nearby detectors sample energy flow in a jet $\mathcal J$ produced by the hard
process $H$. In the transverse plane we rescale the separation of detectors 1 and 3 
to unity. 
Detector 2 sits at $z$,
so the other two sides have lengths $|z|$ and $|1-z|$.}
\label{fig:illustration}
\end{figure}

An important question is how these observations extend beyond leading order,
which poses both a computational challenge
and an opportunity to gain new insights. Previous higher-order studies 
on multi-point ECs
 have largely focused on projected observables,
in which part of the detector geometry is integrated
out~\cite{Chen:2020vvp,Chen:2023zlx,Lee:2026zyl}. 
In this \emph{Letter}, we overcome this limitation for the collinear E3C in $\mathcal{N}=4$ SYM by computing its full shape dependence at NLO analytically.
In particular, the real
correction to the E3C probes the same tree-level splitting as the LO E4C, but with one
daughter left unmeasured,  allowing us to explore how detector measurements shape the analytic structure of physical observables.

Intriguingly, elliptic geometry emerges from the phase-space integration over the unmeasured
particle in overlapping splitting channels, in contrast to the purely polylogarithmic structure of the LO E4C.
With the newly identified elliptic sector in the physical observable, 
our results can guide further explorations in both \(\mathcal{N}=4\) SYM and QCD and,
through the squeezed-limit expansion, provide new data
for the light-ray operator product expansion (OPE)~\cite{Kravchuk:2018htv,Kologlu:2019mfz,Chang:2020qpj,Chen:2021gdk,Chen:2022jhb,Chang:2022ryc}.

\section{Precision energy correlators beyond leading order}

We study the E3C in the collinear limit, where three nearby
detectors resolve the daughters of a single parent parton
of energy $E_J$.
At leading power, the E3C factorizes into a source-dependent
hard function $H$ and a universal jet function
$\J$~\cite{Dixon:2019uzg,Chen:2020vvp}.
The hard function describes the inclusive energy distribution
of the parent parton, 
while the jet function encodes the energy
correlations among its collinear daughters
(see Fig.~\ref{fig:illustration}).
In what follows, we focus on the analytic calculation of the latter.

\begin{figure}[tbp]
 \centering
 \resizebox{0.84\columnwidth}{!}{%
\begin{tikzpicture}[x=1cm,y=1cm,
  detector/.style={circle,draw=illuDet!75!black,fill=illuDet,inner sep=1.9pt},
  side/.style={draw=illuJet!78!black,line width=.75pt},
  emitted/.style={draw=illuInkB,line width=.65pt},
  every node/.style={font=\small}]
  \node[font=\small\bfseries,text=illuInk] at (4.05,3.77)
       {Common $f$-graph integrand};
  \begin{scope}[shift={(4.05,2.98)},x=.82cm,y=.65cm]
    \coordinate (north) at (-.08,.84);
    \coordinate (south) at (.21,-.38);
    \coordinate (p1) at (-1,-.72);
    \coordinate (p2) at (1,-.72);
    \coordinate (p3) at (.47,-.07);
    \coordinate (p4) at (0,.15);
    \coordinate (p5) at (-.47,-.07);
    \draw[illuInk,line width=.55pt] (p1)--(p2)--(p3)--(p4)--(p5)--cycle;
    \foreach \i in {1,...,5} {
      \draw[illuInk,line width=.55pt] (north)--(p\i) (south)--(p\i);
    }
    \draw[illuDet!90!black,line width=.70pt,dash pattern=on 1.6pt off 1.2pt]
       (north)--(south);
    \foreach \point in {north,south,p1,p2,p3,p4,p5}
       \fill[illuInk] (\point) circle[radius=1.1pt];
  \end{scope}
  \foreach \center/\polygon/\collinear in
    {2.30/hexagon/3,5.80/heptagon/4} {
    \draw[illuInkB,-stealth,line width=.55pt] (4.05,2.42) -- (\center,1.95);
    \node[font=\scriptsize,align=center,text=illuInkB,inner sep=1pt] at (\center,1.62)
       {Null \polygon\\$1\!\to\!\collinear$ collinear limit};
  }
  \foreach \center/\channel/\n in {2.30/Virtual/3,5.80/Real/4} {
    \begin{scope}[shift={(\center,0)}]
      \node[font=\small\bfseries] at (0,.97) {\channel};
      \coordinate (o) at (-1.03,-.72);
      \coordinate (p) at (1.03,-.72);
      \coordinate (q) at (-.32,.61);
      \fill[illuJet!6] (o)--(p)--(q)--cycle;
      \draw[side] (o)--(p)--(q)--cycle;
      \ifnum\n=4
        \coordinate (em) at (.96,.46);
        \draw[emitted,densely dashed] (o)--(em)--(p) (q)--(em);
        \draw[emitted,->] (em)--(1.42,.85);
        \draw[emitted,fill=white] (em) circle (2pt);
        \node[anchor=north west,inner sep=2pt] at (em) {$z_4$};
      \else
        \draw[side,->] (.99,.52) arc (22:338:.24);
        \node[font=\scriptsize] at (.77,.43) {$\ell$};
      \fi
      \node[detector,label=below:$0$] at (o) {};
      \node[detector,label=below:$1$] at (p) {};
      \node[detector,label=left:$z$] at (q) {};
      \ifnum\n=4
        \node at (0,-1.60) {$\displaystyle\int\![\dd^4\xi]_\eps\,\dbar^{2-2\eps}z_4$};
      \else
        \node at (0,-1.60) {$\displaystyle\int\![\dd^3\xi]_{\eps}\,\dbar^{4-2\eps}\ell$};
      \fi
    \end{scope}
  }
\end{tikzpicture}%
}
 \caption{The two NLO contributions arise from different null-polygon limits of the same seven-point $f$-graph. Filled dots mark the detectors and the open dot the unmeasured direction $z_4$. Both channels integrate over energy fractions, with an additional loop integral in the virtual channel.}
 \label{fig:realvirtual}
\end{figure}
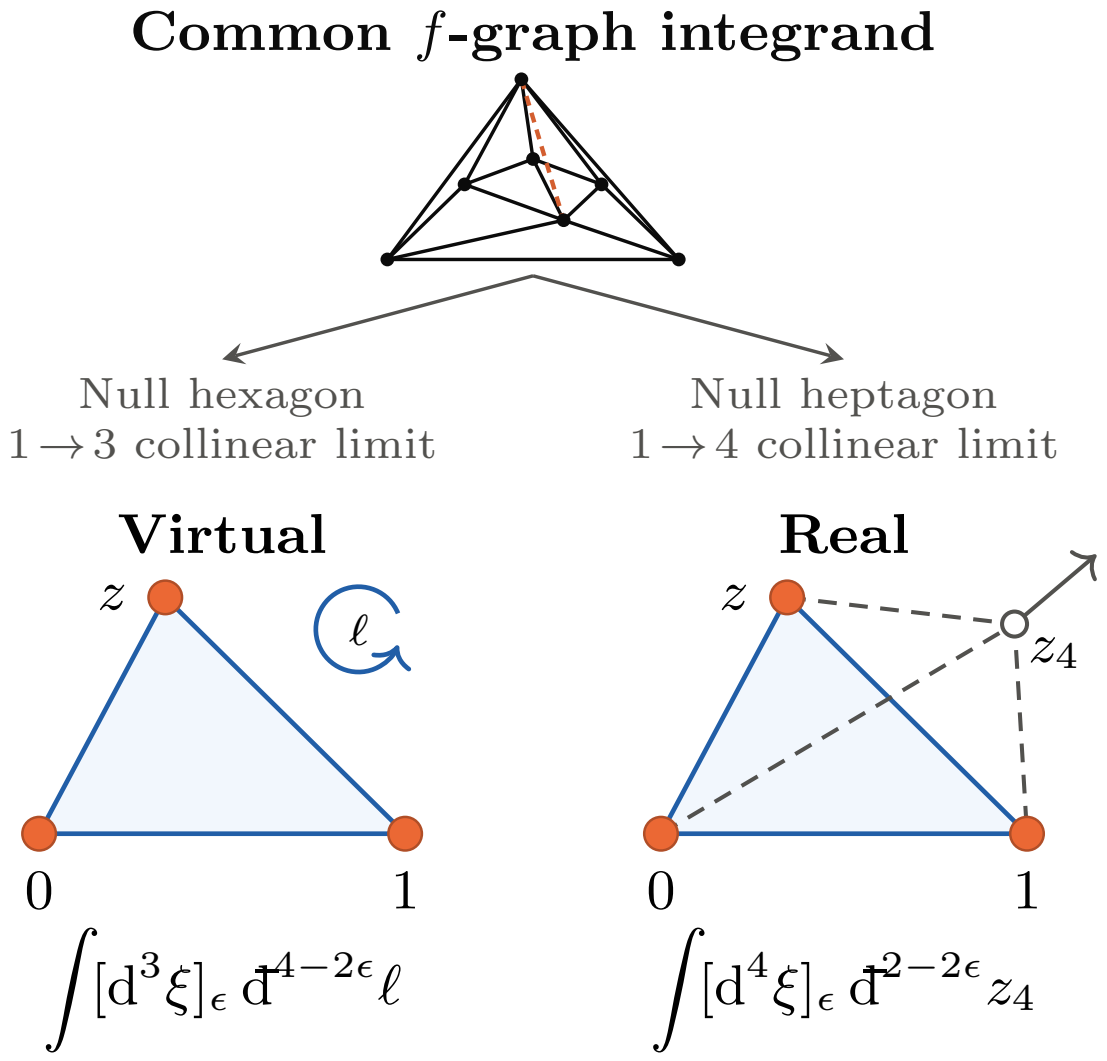

The jet function is obtained by integrating multi-collinear
splitting functions against the energy-weighted detector
measurement~\cite{Ritzmann:2014mka,Dixon:2019uzg}.
We parametrize the directions of the collinear particles by
complex coordinates $z_i$ in the transverse plane illustrated in Figs.~\ref{fig:illustration}
and~\ref{fig:realvirtual}, with
$z_{ij}=z_i-z_j$.
Rescaling the reference angular separation
$x_L=(1-\cos\theta_{13})/2$ to unity, we place the three detectors
at $(z_1,z_2,z_3)=(0,z,1)$ and define
$u=z\bar z$ and $v=(1-z)(1-\bar z)$.

Following the notation of Ref.~\cite{Chicherin:2024ifn}, we parametrize the collinear
splitting kinematics in terms of $x_i$ and $z_i$.
For a given set of daughters $I=\{i_1,\ldots,i_k\}$, we define
\begin{equation}
\begin{aligned}
 x_I 
 =\sum_{a=1}^k x_{i_a}, \quad 
 s_I 
 =\sum_{a<b}x_{i_a}x_{i_b}|z_{i_ai_b}|^2,
\end{aligned}
\end{equation}
with the energy fractions given by
$\xi_i=E_i/E_J=x_i/x_{1,\ldots,N}$.

At LO, the tree-level $1\to3$ splitting gives the shape
function $\GLO$~\cite{Chen:2019bpb}.
At NLO, the one-loop $1\to3$ and tree-level $1\to4$ splittings
give the virtual and real contributions, respectively
(Fig.~\ref{fig:realvirtual}).
The virtual correction measures all three daughters at fixed
detector positions, while the real correction also integrates
over the transverse position $z_4$ of the unmeasured daughter.
Factoring out the overall angular scale and setting $E_J=1$,
the two contributions read
\begin{align}
 \J^V &= \int [\dd^3\xi]_{\eps} \,\xi_1\xi_2\xi_3
 \sum_{\sigma\in S_3}
 \mathcal P^{(1)}_{1\to3}(\sigma),
 \label{eq:jetvirtual}\\
 \J^R &= \int [\dd^4\xi]_{\eps}\,\dbar^{2-2\eps}z_4\,
 \xi_1\xi_2\xi_3
 \sum_{\sigma\in S_4}
 \mathcal P^{(0)}_{1\to4}(\sigma),
 \label{eq:jetreal}
\end{align}
where we introduce the integration measures in
$d=4-2\eps$ dimensions,
\[
 [\dd^N\xi]_{\eps} \mathrel{:=}
 \delta\!\Bigl(1-\sum_{i=1}^N\xi_i\Bigr)
 \prod_{i=1}^N \xi_i^{1-2\eps}\,\dd\xi_i,\qquad
 \dbar^D \mathrel{:=} \frac{\dd^D}{\pi^{D/2}}.
\]

One way to extract the virtual and real splitting kernels is to take the $N$-collinear limit of the $(N+3)$-point squared amplitudes for $N=3,4$, respectively. The corresponding integrands follow from a common seven-point $f$-graph of the three-loop four-point stress-tensor multiplet correlator~\cite{Eden:2011we,Heslop:2018zut,He:2024hbb}, shown in Fig.~\ref{fig:realvirtual}. For the real correction all seven points lie on a null heptagon. We take four adjacent legs collinear before integrating inclusively over an undetected particle. For the virtual correction a null hexagon leaves the seventh point as the loop coordinate. We integrate at generic kinematics and impose the triple-collinear limit afterwards.

\emph{Virtual one-loop integration.}--- The virtual jet function can be constructed from 
a subtracted integral in $d=4-2\eps$ dimensions that isolates the one-loop $1\to3$ splitting.  For each daughter ordering $\sigma$, with $v_e = x_1 x_2 x_3/x_{1,2,3}^3$,
\begin{equation}
\begin{aligned}
 \mathcal J^V_{\sigma}
 & =\int\frac{\dd^3 x}{\mathrm{GL}(1)}\,
 \frac{v_e^{-2\eps}}{x_{1,2,3}^{3}\, |z_{12}z_{23}|^2}\, \lim_{1 \parallel 2 \parallel 3} \\
 &\quad\times \int \dbar^{d} y_a
 \Big[ \mathcal{I}_{6,1} - \mathcal{I}_{6,0} \times \mathcal{I}_{4,1} 
 \Big].
 \end{aligned}
 \label{eq:virtualprojective}
\end{equation}
$\mathcal{I}_{6,1}$ is the null-hexagon limit of the seven-point $f$-graph, giving the dual conformal integrand of the six-point squared amplitude,
\[
\begin{aligned}
 \mathcal I_{6,1}={}&B_{1234}\,\frac{(1 \cdot 3)(2 \cdot 4)}{(1 \cdot 4)}
 \left[ \frac{(1 \cdot 5)(2 \cdot 4)}{(2 \cdot 5)}+\frac{(1 \cdot 3)(4 \cdot 6)}{(3 \cdot 6)}\right] \\
 &+B_{1235}\,(1 \cdot 3)(2 \cdot 5)\\
 &+B_{1245}\,\frac{(1 \cdot 4)(2 \cdot 6)(3 \cdot 5)+(1 \cdot 3)(2 \cdot 5)(4 \cdot 6)}{2(3 \cdot 6)}\\
 &+P_{23456}\,\frac{(1 \cdot a)(2 \cdot 4)(3 \cdot 5)(4 \cdot 6)}{(1 \cdot 4)} \quad +\text{cyclic}.
\end{aligned}
\]
We write $(i \cdot j)=(y_i-y_j)^2$, with $(i \cdot i{+}1)=0$ cyclically, and the six cyclic shifts act on the external labels. The loop point is $y_a$. The box $B_{i\cdots j}$ and pentagon $P_{i\cdots j}$ denote the product of $1/(k \cdot a)$ over the listed labels.
In the subtraction term, $\mathcal{I}_{6,0} = 2 r_6$ accounts for the tree-level $1 \to 3$ splitting, with $r_6$ explicitly given in \cite{He:2024hbb}.  $\mathcal{I}_{4,1}$ is the loop integrand for the underlying four-point squared amplitude,
\[
 \mathcal I_{4,1}=(3 \cdot 5)(4 \cdot 6)\,B_{3456},
\]
obtained by taking the null-quadrilateral limit $(3 \cdot 4)=(4 \cdot 5)=(5 \cdot 6)=(6 \cdot 3)=0$ on  a five-point $f$-graph labeled by $(3,4,5,6,a)$.

Reducing the
numerator pentagons in $\mathcal{I}_{6,1}$ leaves 15 scalar boxes through $O(\eps^0)$, comprising six one-mass,
three two-mass-easy and six two-mass-hard. The dimension-shifted pentagons are
finite at generic kinematics and enter with an explicit $\eps$.
After analytically continuing the integrated result to Minkowski kinematics, we take the triple-collinear limit by sending $(2 \cdot 6),(1 \cdot 3),(3 \cdot 6) \to0$.
Finally, integrating over the energy with HyperInt~\cite{Panzer:2014gra,Panzer:2014caa} yields generalized polylogarithms (GPLs)~\cite{Goncharov:1998kja} through weight four at $O(\eps^0)$.

\emph{Real phase-space integration.}---The tree-level $1\to4$ splitting function $\mathcal G_4$ was obtained in Ref.~\cite{Chicherin:2024ifn}. To construct $\J^R$, we first add the seed $\mathcal J^R_{\sigma}(u,v)$ and its image under $u\leftrightarrow v$, then sum over the six permutations of the three detectors ($S_3$). In projective energy variables the seed reads
\begin{equation}
\begin{aligned}
 \mathcal J^R_{\sigma}
 & =\int\frac{\dd^4 x}{\mathrm{GL}(1)}\,
 \frac{r_e^{-2\eps}}{x_{1,2,3,4}^{3}\,x_4}\,\dbar^D z_4\\
 &\quad\times
 \left[
 \frac{\mathcal G_4}{|z_{12}|^2\,|z_{23}|^2\,|z_{34}|^2}
 +(3\leftrightarrow4)
 \right].
 \end{aligned}
 \label{eq:realprojective}
\end{equation}
In Eq.~\eqref{eq:realprojective}, $r_e=x_1x_2x_3x_4/x_{1,2,3,4}^{4}$, $z_4$ is the unmeasured direction, and $D=2-2\eps$.

The infrared divergences of the real contribution to the jet function arise when the unmeasured parton becomes soft or collinear to any of the measured partons. The collinear expansion also introduces an ultraviolet divergence in the angular integral as $|z_4|\to\infty$. Dimensional regularization controls all these singular limits.
At fixed energies, the angular integration takes the form of
$D$-dimensional bubble or triangle integrals with effective internal masses, which
can be evaluated using  Feynman parametrization.
The singular limits are then mapped onto the boundaries of
parameter space.
We choose variables that expose the soft and collinear scalings and perform nested subtraction following the ideas of sector decomposition~\cite{Binoth:SectorPhaseSpace}.
We integrate the subtraction terms exactly over the singular variables. We then expand the finite remainder in $\eps$ and integrate term by term, using HyperInt for the linearly reducible integrals. The elliptic sector enters through the
finite integrations.

\emph{Hard function.---}
Combining the real and virtual contributions cancels
the infrared poles associated with soft and detector-collinear
divergences, leaving
\begin{equation}
 \mathcal{J}^R+\mathcal{J}^V
 =-\frac{3}{2\epsilon}\mathcal{J}^{\rm LO}
 +\mathcal{O}(\epsilon^0).
\end{equation}
The remaining single pole, originating from the wide-angle
endpoint of the jet function, cancels against that of the
hard function in the physical E3C.

The hard function counts partons of energy fraction $x$ in
the source rest frame, initiating a jet with energy $E_J=xQ/2$, where $Q$ is the source energy.
For a local color-singlet source $\mathcal{O}$ in the
stress-tensor multiplet, the bare hard function is given by
\begin{equation}
 H(x)=\sigma_{\mathcal{O}}^{-1}
 \sum_N\int \dd\Phi_N\,|F_N^{\mathcal{O}}|^2
 \sum_i\delta(x-2E_i/Q),
\end{equation}
where $F_N^{\mathcal{O}}=
\langle p_1,\ldots,p_N|\mathcal{O}(0)|0\rangle$
is the $N$-point form factor~\cite{Brandhuber:2011tv}, $\sigma_{\mathcal{O}}$ is the inclusive cross section, and $\dd\Phi_N$ is the $N$-body on-shell phase-space measure.
At NLO, expanding $H(x)=H^{(0)}(x)+a\,H^{(1)}(x)+\mathcal{O}(a^2)$, with $a= N_c\, g_\text{YM}^2/(4 \pi^2)$, the relevant quantity is the fourth Mellin moment
of the bare one-loop hard function, for which we obtain at $\mu=Q$ in the $\MSbar$~scheme
\begin{equation}
 \int_0^1 \dd x\,\left(\frac{x}{2}\right)^3 H^{(1)}(x)
 =\frac{3}{8\epsilon}+\frac{17}{16}+\mathcal{O}(\epsilon),
\end{equation}
whereas at Born level $\int_0^1 \dd x\,(x/2)^3 H^{(0)}(x)=1/4$.
The precise cancellation of poles in the convolution between the hard and jet functions renders the E3C finite.

\section{Results}

The collinear limit of the normalized E3C at NLO can be written as
\begin{multline}
    \frac{1}{\sigma_{\mathcal O}}\frac{\dd^3\sigma}{\dd x_L \dd^2 z}=\frac{a^2}{4\pi x_L} G^\text{LO}(z)\\+\frac{ a^3}{16\pi x_L}\left[G^\text{NLO}(z)+\left(17+6\ln x_L\right)G^\text{LO}(z)\right]\,.
    \label{eq:jetresult}
\end{multline}
Here $\dd^2 z=\dd\text{Re}\,z\,\dd\text{Im}\,z$ and $G^\text{LO}$ is the LO result in Ref.~\cite{Chen:2019bpb}. At NLO, we can split $G^\text{NLO}$ into a polylogarithmic part $G^\text{NLO}_\text{GPL}$ and an elliptic part $G^\text{NLO}_\text{ell}$. 
The polylogarithmic part is single-valued on the physical slice $\zb=z^*$ and has the weight expansion
\begin{equation}
 \GNLO_{\rm GPL}=\sum_{m=0}^4\sum_{n=1}^{d_m} R_n^{(m)}(z,\zb)\,g_n^{(m)}(z,\zb),
 \label{eq:gplsum}
\end{equation}
with rational $R_n^{(m)}$ and pure $g_n^{(m)}$ of weight $m$, where $(d_0,d_1,d_2,d_3,d_4)=(1,2,8,24,23)$.
The function space is spanned by the following eight symbol letters~\cite{Goncharov:2010jf}
\begin{equation}
 \{z,\,\zb,\,1-z,\,1-\zb,\,z-\zb,\,u-v,\,u-1,\,v-1\}.
 \label{eq:alphabet}
\end{equation}
The first four letters encode the side ratios and angles. The letter $z-\zb$ measures the oriented
area of the triangle and first occurs at weight three. The last three letters are differences of
squared sides and vanish on isosceles triangles.

For $m\ge1$, the symbol of $g_n^{(m)}$ can be written using only $u=z\zb$ and $v=(1-z)(1-\zb)$ as \emph{first entries}. Their zeros and poles on the physical slice mark the three detector coincidences $z=0,1,\infty$. An isosceles letter can appear after the first discontinuity. For example, the symbol of $\Li_2(1-u)$ is $-u\otimes(1-u)$, with the side ratio $u$ followed by the difference $1-u$. The other isosceles pairs follow by relabeling the detectors. The area letter $z-\zb$ first appears in the third entry. The \emph{adjacency condition} permits consecutive letters from $\{z-\zb,u-v,u-1,v-1\}$ only when the two letters are identical.

Single-valuedness on $\zb=z^*$ means that a function returns to its original value on any closed path avoiding its singularities. This holds for $\GNLO_{\rm GPL}$ and for each basis function through weight four. Around $0$, the opposite shifts $\pm2\pi i$ of $\ln z$ and $\ln\zb$ cancel in $\ln u$, and likewise for $\ln v$ around $1$. 

The weight-one basis is $\ln u,\ln v$. The eight weight-two functions comprise their three quadratic products, $\pi^2$, three parity-even dilogarithmic combinations
related by detector $S_3$ permutations, and one proportional to the Bloch-Wigner dilogarithm.
Classical polylogarithms suffice for all 24 weight-three functions, which include
Zagier's single-valued trilogarithm at $z$ and $1-z$~\cite{Zagier:1991}.
The Supplemental Material gives the complete basis through weight three.
At weight four, imposing the first entry condition and adjacency leaves 81 independent integrable symbols.
The symbols of the $g_n^{(4)}$ entering $\GNLO_{\rm GPL}$ span a 23-dimensional subspace. Some of these basis functions cannot be converted to classical polylogarithms and we express them with GPLs. We provide all 23 functions in the ancillary files.

\begin{figure}[!t]
\centering
\definecolor{channelTwoThreeFour}{HTML}{885773}
\begin{tikzpicture}[x=1cm,y=1cm,line cap=round,line join=round,font=\scriptsize,>=Latex]
  \path[use as bounding box] (-0.05,-0.05) rectangle (8.28,3.15);

  \node[anchor=west,font=\scriptsize\bfseries] at (0.00,2.98) {(a)};
  \coordinate (V) at (0.38,1.62);
  \coordinate (p1) at (2.55,2.55);
  \coordinate (p2) at (2.55,1.92);
  \coordinate (p3) at (2.55,1.25);
  \coordinate (p4) at (2.55,0.62);
  \draw[very thick,illuInk] (0.02,1.62)--(V);
  \foreach \p in {p1,p2,p4}{\draw[thick,illuInk] (V)--(\p);}
  \draw[thick,densely dashed,illuInkB] (V)--(p3);
  \filldraw[fill=illuDet,draw=illuDet!72!black,line width=.35pt] (p1) circle (1.8pt);
  \filldraw[fill=illuDet,draw=illuDet!72!black,line width=.35pt] (p2) circle (1.8pt);
  \draw[fill=white,draw=illuInkB!50!white,line width=.8pt] (p3) circle (1.7pt);
  \filldraw[fill=illuDet,draw=illuDet!72!black,line width=.35pt] (p4) circle (1.8pt);
  \node[right=2pt] at (p1) {$1$};
  \node[right=2pt] at (p2) {$2$};
  \node[right=2pt,text=illuInkB] at (p3) {$4$};
  \node[right=2pt] at (p4) {$3$};

  \draw[decorate,decoration={brace,amplitude=3.2pt},draw=illuJet!72!black,line width=.8pt]
    (3.12,2.68)--(3.12,1.13);
  \node[text=illuJet!72!black,anchor=south] at (3.12,2.72) {$s_{124}$};
  \draw[decorate,decoration={brace,amplitude=3.2pt},draw=channelTwoThreeFour,line width=.8pt]
    (3.40,2.05)--(3.40,0.49);
  \node[text=channelTwoThreeFour,anchor=north] at (3.40,0.45) {$s_{234}$};

  \draw[-{Latex[length=2mm]},line width=.7pt,illuInkB] (3.85,1.62)--(4.92,1.62);
  \node[anchor=south] at (4.39,1.74) {$\int\!\dd^2 z_4$};

  \node[anchor=west,font=\scriptsize\bfseries] at (5.14,2.98) {(b)};
  \coordinate (L) at (5.30,1.62);
  \coordinate (R) at (7.95,1.62);
  \draw[line width=1.0pt,illuJet!72!black] (L) .. controls (5.98,2.56) and (7.27,2.56) .. (R);
  \draw[line width=1.0pt,channelTwoThreeFour] (L) .. controls (5.98,0.68) and (7.27,0.68) .. (R);
  \fill[illuInk] (L) circle (1.4pt); \fill[illuInk] (R) circle (1.4pt);
  \node[text=illuJet!72!black,anchor=south] at (6.625,2.34) {$(1,2)$};
  \node[text=channelTwoThreeFour,anchor=north] at (6.625,0.90) {$(2,3)$};
\end{tikzpicture}
\caption{Origin of the elliptic curve. (a) The channels $s_{124}$ and $s_{234}$ share the unmeasured daughter 4 (dashed).
(b) At fixed energy fractions, the angular integral gives a bubble whose two effective masses are set by the indicated pairs. Integrating over the energy fractions yields the quartic in Eq.~\eqref{eq:fbquartic_example}.}
\label{fig:ellorigin}
\end{figure}
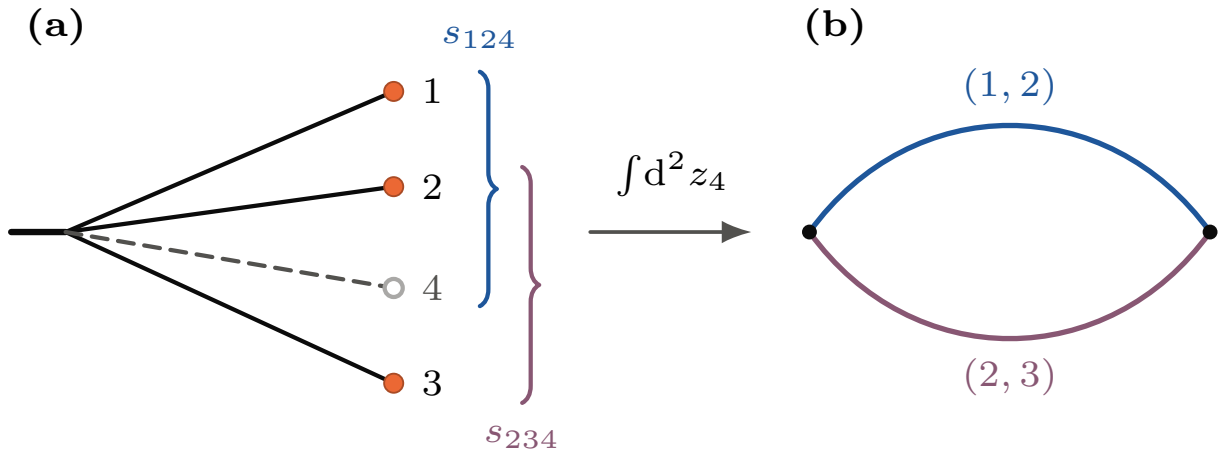

\emph{Elliptic contribution.}---
Of the 21 terms in the color-ordered $1\to4$ splitting function,
18 contain only one irreducible denominator quadratic in
the energy variables $x_i$.
For these terms, the angular integration in $\mathcal J^R$
reduces to bubble or triangle integrals with a \emph{single massive}
propagator in $D=2-2\eps$ dimensions.
The subsequent energy integrations yield multiple
polylogarithms.
The remaining three terms involve overlapping three-particle
channels, $s_{124}$ and $s_{234}$ after relabeling, which share the unmeasured
direction $z_4$.
After the angular and energy integrations,
the remaining Feynman-parameter integral in $t$ runs over the
genus-one curve
\begin{equation}
 w^2=\mathcal Q(t,u,v)=(1+vt+ut^2)^2-4ut^2.
 \label{eq:fbquartic}
\end{equation}
This defines a $\Gamma_0(4)$ family of elliptic curves. 
To illustrate how this curve emerges, we consider a finite integral contributing to $\mathcal J^R$,
\begin{align}
 \mathcal J_{\rm 2Tri}
 ={}&\int\frac{\dd^4x}{\mathrm{GL}(1)}
 \int\!\dbar^2 z_4\,
 \frac{x_4}{x_{1,2,3,4}\,s_{124}s_{234}} .
 \label{eq:fbstart}
\end{align}
Its counterpart in LO E4C  is the master integral $A_{23}$ listed in
Appendix~B of~\cite{Chicherin:2024ifn}, where cubic symbol letters arise at fixed detector directions~\cite{Kaufman:2026zrn}.
Here we integrate over one direction $z_4$.
At fixed energies, it takes the form of a 
two-dimensional bubble with \emph{two massive} propagators, as illustrated in Fig.~\ref{fig:ellorigin}.

Remarkably, $\mathcal J_{\rm 2Tri}$ admits a representation
as a two-fold integral over a four-dimensional scalar box
belonging to the one-loop $n$-gon
family~\cite{NandanStar1301,BourjailyAllMass1912}.
Joining the two channels into $t\,s_{124}+s_{234}$ with Feynman parameter $t$, we integrate over $z_4$ and introduce $s =t x_1/x_3$.
At fixed $(s,t)$, the remaining integrations map onto a projective scalar box $E_{4,0}$
characterized by a quadric matrix~\cite{ArkaniHamedYuan1712}
\begin{equation*}
 Q=\frac{1}{2}
 \begin{pmatrix}
  0 & 1 & V & U\\
  1 & 2 & 1 & 1\\
  V & 1 & 0 & 1\\
  U & 1 & 1 & 0
 \end{pmatrix}
 \quad\text{with}\quad
 \begin{aligned}
  U&=\frac{(1+t)(s+t)}{t(1+s)},\\ 
  V&=\frac{s}{(1+s)(s u +v)}.
 \end{aligned}
\end{equation*}
The single nonzero diagonal entry of $Q$ specializes
the all-mass box to one with a single massive internal
propagator~\cite{BourjailyAllMass1912}.
Its determinant root, $4\sqrt{\det Q}=U+V-1$,
is rational in both $s$ and $t$.
In terms of the normalized weight-two box $I_4(Q)$,
we arrive at the representation
\begin{equation}
\mathcal J_{\rm 2Tri}
 =\int_0^\infty\frac{\dd t}{Y}
 \int_0^\infty\dd \ln
 \frac{s- s_+}{s-s_-}\,
 I_4(Q)\,,
 \label{eq:a23onefold}
\end{equation}
where $s_+>s_-$ are the two roots of $(us+v)(s+t^2)+ts$. Their separation is $s_+-s_-=Y/u$, with $Y$ the positive square root of the discriminant,
\begin{equation}
 Y^2=v^2\mathcal Q(t,u/v,1/v).
 \label{eq:fbquartic_example}
\end{equation}
The inner integration in Eq.~\eqref{eq:a23onefold} yields pure weight-three GPLs,
while the outer integration runs over a genus-one curve which can be identified with  
the one governing the jet function (see Eq.~\eqref{eq:fbquartic}) by a detector permutation.

After investigating the full elliptic sector of $\mathcal{J}^R$, we express the elliptic contribution $G_\text{ell}^\text{NLO}$ in terms of iterated integrals of one-forms
on this elliptic curve~\cite{Brown:2011wfj,Broedel:2017kkb}.
Each $\alpha_i(t_i)$ includes its differential $\dd t_i$. With $I[\,]=1$ we define
\begin{equation}
    I[\alpha_1,\ldots,\alpha_n]=\int_{0<t_n<\cdots<t_1<\infty}\!\!\alpha_1(t_1)\cdots\alpha_n(t_n).
 \label{eq:ellwords}
\end{equation}
The path starts on the sheet $w(0)=1$ and passes above poles on the positive real axis.
At the endpoints we take the constant terms in $\ln t$ as $t\to0$ and in $\ln[1/(ut)]$
as $t\to\infty$.

\begin{figure}[!t]
\includegraphics[scale=0.99]{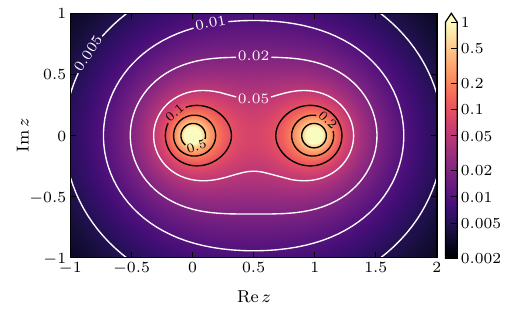}
\caption{The collinear E3C distribution in the $z$ plane. We set $a=0.04$ and $x_L=0.01$.}
\label{fig:zplane}
\end{figure}

In our real emission calculation, the factors  $1-zt$ and $1-\zb t$ in the denominator produce simple
poles in the outermost integration. For generic detector shapes, each pole $t=1/p$ corresponds to two points on the curve, with $w=\pm(1-u)/p$. We isolate their residues with the differentials
\begin{equation}
 \psi_p=\frac{(1-u)\,\dd t}{(pt-1)w},\qquad p=z,\zb,
\end{equation}
which have residues $+1$ and $-1$ at these two points.
Subtracting each $\psi_p$ times the residue of the outer differential at $w=(1-u)/p$ leaves a real one-form
$\Omega$. This allows us to decompose the outermost differential and write the elliptic part for one single permutation $\cE(z,\zb)$ as
\begin{equation}
 \cE(z,\zb)=\Phi_R+\frac{W[\Omega]}{24u^3}
 -\text{Re}\!\left[\frac{1+\zb^2}{12u\zb}
 \left(W[\psi_{\zb}]+\frac{\Phi_c}{480}\right)\right].
 \label{eq:ellcompleted}
\end{equation}
Here $W[\alpha]$ takes the form
\begin{widetext}
\begin{align}
W[\alpha]&=\Big\{\pi^2\ln(u^2v)-18\zeta_3
   +12\text{Re}\,\!\Big[2\Li_3(z)+2\Li_3(1-z)
                   -\ln u\,\Li_2(z)-\ln v\,\Li_2(1-z)\Big]\Big\}\,I[\alpha]\nn\\
 &+\pi^2 I[\alpha,\eta_1+2\eta_2+\eta_4]
   +3\ln u\,\ln v\,I[\alpha,2\eta_1+\eta_2+\eta_4]
   -12i\text{Im}\,\!\bigl[\Li_2(z)+\tfrac12\ln u\,\ln(1-z)\bigr]\,I[\alpha,\eta_3]\nn\\
 &+6\ln u\,\Bigl(I[\alpha,3\eta_1+\eta_4,\omega_0-\omega_{-1}]-I[\alpha,2\eta_1+\eta_2+\eta_4,\omega_{1/u}]\Bigr)+6\ln v\,\Bigl(I[\alpha,\eta_1,2\omega_{-1}-\omega_0]+I[\alpha,\eta_2,\omega_0]\Bigr)\nn\\
 &-12 I[\alpha,2\eta_1+\eta_4,\omega_0,\omega_{-1}]
   +6 I[\alpha,2\eta_1+\eta_2+\eta_4,\omega_0-\omega_{1/u},\omega_0]
   +6 I[\alpha,2\eta_1-\eta_2+\eta_4,\omega_1,\omega_0]\,.
\label{eq:ellW}
\end{align}
\end{widetext}
The inner one-forms are
\begin{align}
 \eta_1&=\Bigl(ut-\tfrac1t\Bigr)\frac{\dd t}{w},\qquad
 \eta_4=\Bigl(v+\tfrac4t\Bigr)\frac{\dd t}{w},\nn\\
 \eta_2&=\psi_z+\psi_{\zb}+(1-u)\frac{\dd t}{w},\nn\\
 \eta_3&=\psi_z-\psi_{\zb}+(z-\zb)\frac{1-t}{1+t}\frac{\dd t}{w},\nn\\
 \omega_s&=\frac{\dd t}{t-s},\qquad s=-1,0,1,1/u\,.
\end{align}
$\Phi_R$ and $\Phi_c$ are the polylogarithmic completions for $W[\Omega]$ and $W[\psi_{\bar{z}}]$ respectively, and each combination is single-valued on $\zb=z^*$.
The explicit forms of $\Omega$, $\Phi_R$ and $\Phi_c$,
together with a numerical evaluator, are supplied in the ancillary files.
Adding $S_3$ permutations we obtain the elliptic part for $\text{Im}\,z>0$
\begin{multline}
 G^\text{NLO}_\text{ell}=2\bigg[\cE(z,\zb)+\cE(1-\zb,1-z)\\
 +\frac{1}{v^2}\,\cE\!\left(\frac{\zb}{\zb-1},\frac{z}{z-1}\right)\bigg].
 \label{eq:ellsum}
\end{multline}

Fig.~\ref{fig:zplane} shows the collinear E3C distribution at NLO from Eq.~\eqref{eq:jetresult}, where we take $x_L=0.01$ and $a=0.04$. The density rises as the third detector approaches either fixed detector at $z=0$ or $z=1$.

\section{Squeezed limit}

The enhancement in Fig.~\ref{fig:zplane} occurs when one side of
the detector triangle becomes much shorter than the other two. Taking the $z\to 0$ limit as an example, we can parameterize the squeezed limit via $z=r e^{i\phi}$ and take $r\to 0$ at fixed $0<\phi<\pi$. Using our analytic expression, we can obtain the squeezed limit expansion to subleading powers. Through order $r^0$ we find
\begin{align}
 \GLO &=\frac{1}{r^2}+\frac{\cos\phi}{r}+\frac{11}{3}-\frac32\zeta_2\notag\\
 &+\Big(\frac{25}{6}-2\zeta_2\Big)\cos 2\phi+O(r), \label{eq:sqLO}\\
 \GNLO &=\frac{8\ln r-28-4\zeta_2+2\zeta_3}{r^2}\nn\\*
 &+\bigl(8\ln r-30-4\zeta_2+2\zeta_3\bigr)\frac{\cos\phi}{r}\nn\\
 &+\left[-\frac{98}{9}+8\zeta_2+
   \left(\frac{514}{9}-\frac{88}{3}\zeta_2\right)\cos 2\phi\right]\ln r\nn\\
 &+\left(-\frac{3914}{27}+\frac{500}{9}\zeta_2-4\zeta_3+24\zeta_4\right)\cos 2\phi\nn\\*
 &-\frac{2522}{27}+\frac{194}{3}\zeta_2-63\zeta_3+16\zeta_4+O(r\ln r).
 \label{eq:sqNLO}
\end{align}
We provide the expression up to $\mathcal{O}\left(r^2\right)$ in the ancillary files.

At leading power, the light-ray OPE fuses the two nearby energy detectors into a
spin-three operator~\cite{Kologlu:2019mfz,Chen:2021gdk}. Its anomalous dimension
$\gamma_3=a+O(a^2)$~\cite{Dixon:2019uzg} gives the scaling $r^{-2+2\gamma_3}$,
which predicts the $8\ln r/r^2$ term in Eq.~\eqref{eq:sqNLO}. Our calculation
determines the accompanying finite matching coefficient. The $\cos\phi/r$ term inherits the same logarithm under detector exchange~\cite{Chen:2021gdk}.
The spin-four anomalous dimension $\gamma_4=3a/2+O(a^2)$ controls the $x_L$ dependence in Eq.~\eqref{eq:jetresult}, so the constant in the $\cos\phi/r$ term differs from the $1/r^2$ term by $4\times(1-3/2)=-2$. At order $r^0$,
the logarithmic and finite coefficients of the isotropic and $\cos 2\phi$ harmonics provide subleading-power OPE data for studying descendants and higher-twist light-ray operators.

\section{Outlook}   

In this \emph{Letter}, we have obtained the first analytic result for the full shape dependence of the collinear E3C at NLO in $\mathcal N=4$ SYM. Our calculation reveals new analytic structures beyond leading order, including constraints on the symbol structure of the polylogarithmic sector and the emergence of elliptic geometry from overlapping splitting channels. 
The method we developed applies to other higher-order energy correlator computations. A natural next step is to extend the NLO E3C calculation for QCD.

Our results provide new insights into the structures that organize energy correlators beyond leading order. In the polylogarithmic sector, the weight-four symbols in our result span a remarkably small subspace of the integrable symbols allowed by the identified first-entry and adjacency conditions, suggesting further analytic constraints. Understanding their origin will be instrumental in developing the analytic bootstrap of energy correlators.

The $N$-point ECs of different multiplicities probe the same multi-parton splitting through different detector measurements, hinting at iterative structures relating their function spaces. The representation of an elliptic integral in this work
suggests that the correspondence between EC and star integrals may extend beyond leading order through additional parameter integrations. This raises the question of whether a universal framework exists that maps the function spaces of $N$-point EC, across multiplicities and perturbative orders, onto those of deformed one-loop $n$-gon integrals. Such a framework could uncover the structures organizing the family of $N$-point EC, and provide a powerful avenue for investigating physical observables beyond the polylogarithmic level.

Finally, the analytic data at subleading powers in the squeezed limit open up opportunities to further explore the structure of the light-ray OPE, in particular the contributions of descendants and higher-twist light-ray operators.

\section{Acknowledgments}

We thank Wen Chen, Chia-Kai Kuo and Cong-Hao Qin for collaborating on the early stages of this project. 
We also thank Hao Chen, Hofie Hannesdottir, and Andrzej Pokraka for useful discussions. 
KY is supported by the National Natural Science Foundation of China (NSFC) under grant No. 12357077. 
XYZ is supported by the MIT Pappalardo Fellowship.
XYZ also thanks the California Institute of Technology and Argonne National Laboratory for hospitality when some of this work was performed. 
Some parts of the computation in this work were performed by Claude Opus 5.5 (Anthropic) and GPT Astra 6.2 (OpenAI). The authors take full responsibility for the validity and accuracy of the results and presentation.

\bibliography{EEC}{}
\bibliographystyle{apsrev4-1}

\newpage
\onecolumngrid
\section*{Supplemental Material}
\label{sec:supp-gpl}

In the supplemental material, we provide the expressions for the polylogarithmic function space in $\GNLO_{\rm GPL}$. As in Eq.~\eqref{eq:gplsum}, it is spanned by polylogarithmic functions up to transcendental weight four. Classical polylogarithms suffice through weight three. At weights zero and one, we have
\begin{equation}
    g_1^{(0)}=1,\quad g_1^{(1)}=\ln u,\quad g_2^{(1)}=\ln v\,.
\end{equation}
The weight-two basis is
\begin{align}
        g_1^{(2)}&=\ln^2 u,\quad g_2^{(2)}=\ln u\,\ln v,\quad g_3^{(2)}=\ln^2 v,\quad g_4^{(2)}=\pi^2,\quad g_5^{(2)}=\Li_2(1-u)+\frac12\ln u\,\ln v,\nn\\
        g_6^{(2)}&=\Li_2(1-v)+\frac12\ln u\,\ln v,\quad g_7^{(2)}=\Li_2\left(1-\frac{u}{v}\right)-\frac12\ln v\,(\ln u-\ln v),\nn\\
        g_8^{(2)}&=2i\,\text{Im}\!\left[\Li_2(z)+\frac12\ln u\,\ln(1-z)\right]\,.
\end{align}
The three parity-even dilogarithms and the Bloch-Wigner function $g_8^{(2)}$ have already appeared at LO~\cite{Chen:2019bpb}.
At weight three, we have 24 transcendental functions.
    \begin{align}
       g_1^{(3)}&=\ln^3 u,\quad g_2^{(3)}=\ln^2 u\,\ln v,\quad g_3^{(3)}=\ln u\,\ln^2 v,\quad g_4^{(3)}=\ln^3 v, \quad g_5^{(3)}=\pi^2\ln u,\quad g_6^{(3)}=\pi^2\ln v, \quad g_7^{(3)}=g_5^{(2)}\ln u,  \nn\\
       g_8^{(3)}&=g_6^{(2)}\ln v, \quad g_9^{(3)}=g_7^{(2)}\ln (uv), \quad g_{10}^{(3)}=g_8^{(2)}\ln u,  \quad g_{11}^{(3)}=g_8^{(2)}\ln v, \quad  g_{12}^{(3)}=\zeta_3\,, \nn\\
        g_{13}^{(3)}&=\Li_3(1-u)+\Li_3\left(1-\frac{1}{u}\right),\quad
        g_{14}^{(3)}=\Li_3(1-v)+\Li_3\left(1-\frac{1}{v}\right),\quad g_{15}^{(3)}=2\Li_3\left(1-\frac{1}{u}\right)+g_5^{(2)}\ln v, \nn\\
        g_{16}^{(3)}&=2\Li_3\left(1-\frac{1}{v}\right)+g_6^{(2)}\ln u,\quad 
        g_{17}^{(3)}=\Li_3\left(1-\frac{u}{v}\right)+\frac12 g_7^{(2)}\ln v,\quad 
        g_{18}^{(3)}=\Li_3\left(1-\frac{v}{u}\right)+\frac12 g_7^{(2)}\ln v,\nn \\
        g_{19}^{(3)}&=2\text{Re}\!\left[\Li_3(z)-\frac{\ln u}{2}\Li_2(z)-\frac{\ln^2 u}{12}\ln(1-z)\right],\quad 
        g_{20}^{(3)}=2\text{Re}\!\left[\Li_3(1-z)-\frac{\ln v}{2}\Li_2(1-z)-\frac{\ln^2 v}{12}\ln z\right],\nn\\
        g_{21}^{(3)}&=2i\text{Im}\Bigg[
        \Li_3\!\left(\frac{z-1}{z-\zb}\right)-\Li_3\!\left(\frac{z}{z-\zb}\right)
        +\Li_3\!\left(\frac{z-u}{z-\zb}\right)
        +\frac{\ln u}{2}\Li_2\!\left(\frac{1-\zb}{1-z}\right)
        +\frac{\ln v}{2}\Li_2\!\left(\frac z\zb\right)\nn\\
        &+\ln z\,\ln(1-\zb)\left(\ln(z-\zb)-\frac12\ln(z-u)\right)
        -\frac18\left(\pi^2+\ln^2\!\big(-(z-\zb)^2\big)\right)\ln(z-\zb)\Bigg],\nn\\
        g_{22}^{(3)}&=2i\text{Im}\Bigg[
        \Li_3(1-z)-\Li_3\left(1-\frac{1}{z}\right)-\Li_3\!\left(\frac{1-u}{1-z}\right)
        -\Li_3\!\left(\frac{1-u}{z-u}\right)\nn\\
        &\quad+\frac{\ln\zb}{2}\left(\Li_2\!\left(\frac{1-u}{1-z}\right)+\Li_2\!\left(\frac{1-u}{\zb-u}\right)\right)
        +\frac{\ln z}{12}\left(\ln^2 z+\pi^2+3\ln v\,(\ln v-\ln u)\right)\Bigg]+\frac12 g_8^{(2)}\ln v,\nn\\
        g_{23}^{(3)}&=g_{22}^{(3)}\!\left(\frac z{z-1},\frac{\zb}{\zb-1}\right),\quad
        g_{24}^{(3)}=g_{22}^{(3)}(1-z,1-\zb).
    \end{align}
The first 12 basis functions are products of lower-weight basis functions and $\zeta_3$. $g_{13-20}^{(3)}$ are parity-even and $g_{21-24}^{(3)}$ are parity-odd. 
$g_{19}^{(3)}$ and $g_{20}^{(3)}$ are Zagier's single-valued trilogarithm at the two detector images~\cite{Zagier:1991}.
$g_{21}^{(3)}$ contains the area letter $z-\zb$.

At weight four, we have 23 basis functions, and some of them cannot be converted to classical polylogarithms. We keep them in GPLs and provide their expressions in the accompanying electronic file.

\end{document}